%% file: main_Brianonly.tex
\documentclass[11pt]{article}

\usepackage{amsmath, amssymb}
\usepackage[T1]{fontenc}
\usepackage[utf8]{inputenc}
\usepackage{graphicx}
\usepackage{hyperref}
\usepackage[round]{natbib}          
\usepackage{geometry}               
\usepackage{times}           
\usepackage{float}           
\usepackage{booktabs}        
\usepackage{caption}
\usepackage{subcaption}
\usepackage{color}
\usepackage{tabularx}
\usepackage{authblk}

\title{Physics-Informed Inference of Ideological Distribution\\ Dynamics in U.S. Legislatures}

\author{Brian Lee}
\author{Francesco Caffrey}
\author{Nikki Raman}
\author{Xin Li\thanks{Corresponding author: \texttt{xl572@georgetown.edu}}}

\affil{\small Department of Mathematics and Statistics,
Georgetown University}

\date{}

\begin{document}

\maketitle

\vspace{-1.5cm}
\begin{abstract}
Understanding the evolution of legislative polarization requires modeling not only individual ideological positions but also how the full distribution of those positions changes over time. We develop a physics-informed inverse framework for learning ideological distribution dynamics from roll-call-based ideal-point estimates. We represent the ideological distribution as a probability density governed by a nonlinear and nonlocal Fokker--Planck equation, in which the drift combines a position-dependent background component with a distribution-dependent interaction kernel. The latter captures effective attraction- and repulsion-like interactions as a function of ideological separation and allows the aggregate drift to change endogenously as the population redistributes. We infer the unknown dynamics from empirical density trajectories and evaluate the learned law through held-out forward evolution without updating the simulated state with subsequent observations. We apply the framework to DW-NOMINATE scores from Voteview and Shor--McCarty common-space scores for U.S. state legislators. Across both settings, the learned dynamics yield meaningful held-out reconstructions while revealing interaction structures that are not uniformly polarizing. Instead, attraction-like and repulsion-like effects coexist at different ideological distances, and the resulting drift contains both outward and inward transport across ideological space. These results suggest that legislative polarization can be modeled as a state- and distance-dependent redistribution process rather than as a uniform force toward ideological extremes. 
\end{abstract}
\vspace{-0.8cm}

\section{Introduction}

Political polarization is a central feature of legislative behavior, and its evolution has been studied through roll-call voting, ideal-point estimation, and dynamical models of ideological change \citep{poolerosenthal1997,poole2005,lu2019polarization,yang2020satisficing}. Quantitative studies of legislative ideology commonly represent lawmakers as points in a low-dimensional latent space inferred from voting behavior. Such representations provide a compact description of ideological position and enable comparisons across legislators, parties, and legislative sessions. However, polarization is fundamentally a population-level phenomenon: changes over time may involve not only shifts in average ideological position, but also changes in dispersion, concentration, multimodality, and the relative mass occupying different regions of the ideological spectrum. A distributional perspective therefore provides information that cannot be fully summarized by individual ideal points or a single scalar measure of polarization.

This perspective motivates a different question from conventional ideological measurement. Rather than asking only where legislators are located at a given time, we seek to characterize the dynamical rule that transforms one distribution of ideological positions into another. Such a formulation is closely related to kinetic and Fokker--Planck models of opinion formation, which describe the collective evolution of interacting populations through drift, diffusion, and interaction mechanisms \citep{toscani2006,during2009,during2015,albi2023}. These models provide a natural language for representing both systematic ideological transport and population-level dispersion. At the same time, standard forward models typically prescribe the interaction mechanism in advance. For empirical legislative data, however, the effective forces governing distributional change are unknown and must instead be inferred from observed ideological distributions.

We therefore formulate ideological evolution as an inverse problem for a nonlinear and nonlocal Fokker--Planck equation. Let $p(t,x)$ denote the probability density of ideological scores at time $t$. We model its evolution as
\begin{equation}
    \partial_t p
    + \partial_x\!\left(b[p]\,p\right)
    - D\partial_{xx}p
    = 0,
\end{equation}
where the drift depends on both ideological position and the current
population distribution:
\begin{equation}
    b[p](t,x)
    =
    b_{\mathrm{ext}}(x)
    +
    \int_I K(x-y)p(t,y)\,dy.
\end{equation}
Here, $b_{\mathrm{ext}}(x)$ represents a position-dependent background drift, while $K(x-y)$ describes an effective interaction as a function of ideological separation. The nonlocal term allows the effective force at a given position to change as the population redistributes. In particular, it allows attraction-like and repulsion-like behavior to coexist at different ideological distances rather than imposing a uniformly outward mechanism.

Recovering such dynamics from observations is naturally connected to physics-informed learning and inverse problems for differential equations \citep{raissi2019,chen2021}. In our setting, empirical ideological densities are constructed from observed ideal-point estimates using kernel density estimation, and the unknown background drift and interaction kernel are inferred by minimizing the residual of the governing Fokker--Planck equation together with boundary and regularization terms. Our formulation instead estimates a single time-invariant dynamical law, consisting of a background drift and an interaction kernel. Once learned, these components are fixed, while the resulting total drift changes endogenously with the evolving density.

We evaluate the framework in two complementary empirical settings. The first uses DW-NOMINATE scores from the Voteview database, which provide roll-call-based ideological estimates for members of the U.S. Congress \citep{poolerosenthal1997,poole2005,voteview}. The second uses the Shor--McCarty common-space ideology scores for U.S. state legislators \citep{shor2011, shor2023}. Although the two datasets differ in their populations, scales, and temporal construction, both provide internally comparable ideological coordinates over time and therefore allow us to study the evolution of full ideological distributions. Because these coordinates are themselves latent quantities estimated from voting data, we interpret the inferred dynamics at the population-density level rather than as direct observations of individual ideological movement. Our empirical analysis yields a common qualitative finding across the two settings. The inferred interaction law is not uniformly repulsive. In the Voteview data, the learned kernel contains attraction-like effects over some ideological separations and stronger repulsion-like effects at larger separations. The resulting aggregate drift exhibits both outward transport over parts of the ideological interior and inward transport near the boundaries. The Shor--McCarty results similarly combine short-range attraction-like behavior with repulsion-like effects at larger separation. Thus, the inferred dynamics describe polarization as a state- and distance-dependent redistribution process arising from competing mechanisms, rather than as a single force that continuously pushes ideological mass away
from the center. 

The contributions of our work are threefold:
\begin{itemize}
    \item \textbf{Distribution-level modeling.}
    We formulate legislative ideological change at the level of the full
    probability distribution, rather than individual trajectories or scalar
    polarization summaries.

    \item \textbf{Physics-informed inverse formulation.}
    We introduce a nonlinear and nonlocal Fokker--Planck inverse problem that
    learns the effective ideological drift from observed density evolution
    while enforcing conservation and boundary constraints.

    \item \textbf{Cross-dataset empirical evaluation.}
    We apply the framework to both congressional and state-legislative ideology
    data and evaluate the learned dynamics through held-out forward evolution.
    The inferred interaction kernels characterize attraction- and
    repulsion-like effects across ideological distance, while the forward
    simulations assess whether the learned law reproduces distributional
    evolution beyond the fitting period.
\end{itemize}

\section{Related Work}
\input{related_work_Brianonly}

\section{Methodology}
\subsection{Data sources}
\input{data_sources}

\subsection{Inverse problems for nonlinear and nonlocal Fokker--Planck model}
\input{Brian}

\section{Results}
\label{sec:results_inverse}

We evaluate the nonlinear and nonlocal Fokker--Planck model in two
empirical settings. The first uses Voteview U.S. House ideology densities,
while the second uses annual densities constructed from the
Shor--McCarty state-legislator data. In both applications, the interaction
law is estimated on an initial fitting period and then held fixed during
forward evolution. Subsequent densities are used only to evaluate the
predicted profiles.

For a predicted density $\widehat p(t,\cdot)$ and its empirical KDE target
$p^{\mathrm{obs}}(t,\cdot)$, we report
\begin{equation}
    \mathrm{MSE}_{t}
    =
    \frac{1}{N_x}
    \sum_{j=1}^{N_x}
    \left[
        \widehat p(t,x_j)-p^{\mathrm{obs}}(t,x_j)
    \right]^2
    \label{eq:inverse_results_mse}
\end{equation}
and
\begin{equation}
    \mathrm{IAE}_{t}
    =
    \int_I
    \left|
        \widehat p(t,x)-p^{\mathrm{obs}}(t,x)
    \right|\,dx.
    \label{eq:inverse_results_iae}
\end{equation}
The IAE is approximated by the trapezoidal rule. Both quantities measure
discrepancy between density curves; they are not percentages of correctly
predicted legislators or votes.

\subsection{Voteview}
\label{sec:results_inverse_voteview}

For the Voteview experiment, the nonlinear dynamics are estimated using
Congresses 79--110 and evaluated on Congresses 111--118. Starting from
the observed density in Congress 110, the fitted background drift
$b_{\mathrm{ext}}$ and interaction kernel $K$ are held fixed while the
nonlinear Fokker--Planck equation is propagated through all eight held-out
Congresses. The simulated density is not replaced by subsequent observed
densities during this forward evolution. The evaluation is therefore a
single-origin, multi-step reconstruction rather than a sequence of
one-step forecasts updated with new observations. Table~\ref{tab:voteview_inverse_results} reports the held-out errors.

\begin{table}[h]
\centering
\caption{Held-out density reconstruction errors on Voteview. All predictions begin from the observed
Congress 110 density.}
\label{tab:voteview_inverse_results}
\begin{tabular}{ccc}
\toprule
Congress & MSE & IAE \\
\midrule
111 & 0.005787 & 0.107551 \\
112 & 0.013151 & 0.181097 \\
113 & 0.010871 & 0.162737 \\
114 & 0.017300 & 0.214933 \\
115 & 0.015079 & 0.191050 \\
116 & 0.009209 & 0.155142 \\
117 & 0.011166 & 0.156860 \\
118 & 0.015834 & 0.184229 \\
\midrule
Mean & 0.012300 & 0.169200 \\
\bottomrule
\end{tabular}
\end{table}

As shown in Table~\ref{tab:voteview_inverse_results}, the mean density MSE
across the eight held-out Congresses is $0.012300$ and the mean IAE is
$0.169200$. The error does not increase monotonically with the forecast
horizon. The smallest MSE occurs in Congress 111 ($0.005787$), while the
largest occurs in Congress 114 ($0.017300$). At Congress 118, the final
evaluation point, the MSE is $0.015834$ and the IAE is $0.184229$. Thus,
errors vary materially across the held-out period rather than simply
accumulating with distance from the initial condition.

The inverse fit also estimates the interaction structure that generates the
drift. Figure~\ref{fig:voteview_inverse_dynamics}a shows the learned
pairwise kernel $K(r)$, with $r=x-y$. Under our sign convention, when
$r>0$, a negative value of $K(r)$ pulls the position at $x$ toward $y$
(an attraction-like or convergence contribution), while a positive value
pushes it farther away (a repulsion-like or separation contribution). The
fitted Voteview kernel is negative over a band of moderate positive
separations and becomes strongly positive at larger separations. The
interaction term therefore does not imply uniformly increasing
polarization. Instead, it combines convergence at some ideological
distances with separation-enhancing pressure when positions are already
farther apart.

Figure~\ref{fig:voteview_inverse_dynamics}b shows the resulting total drift
\begin{equation}
    b[p](t,x)
    =
    b_{\mathrm{ext}}(x)
    +
    \int_I K(x-y)p(t,y)\,dy.
    \label{eq:voteview_results_drift}
\end{equation}
For the Voteview first dimension, positive drift moves density toward
higher ideological scores and negative drift moves it toward lower scores.
To interpret this direction specifically in terms of polarization around
the center of the one-dimensional scale, define the local outward-drift
quantity
\begin{equation}
    \Pi(t,x)=\operatorname{sign}(x)b[p](t,x).
    \label{eq:local_outward_drift}
\end{equation}
Then $\Pi(t,x)>0$ represents locally outward transport away from zero,
whereas $\Pi(t,x)<0$ represents inward transport toward zero. This is a
local directional diagnostic, not a complete scalar measure of
polarization. Using this interpretation, Figure~\ref{fig:voteview_inverse_dynamics}b
shows a mixed pattern. Over much of the interior left side of the scale,
the fitted drift is negative, while over much of the interior right side
it is positive; these signs correspond to outward, polarization-enhancing
transport in those regions. Near the far left boundary the drift turns
positive, and near the far right boundary it becomes strongly negative,
which instead corresponds to inward transport. The fitted field therefore
looks less like an unrestricted push toward $-1$ and $+1$ than a mechanism
that can move interior mass outward while pulling mass back from the
extreme boundaries. The curves also differ across the selected Congresses,
showing that the same fitted $b_{\mathrm{ext}}$ and $K$ generate different
drift fields as the population density changes.

\IfFileExists{figures/voteview_nonlinear_kernel.png}{
\begin{figure}[]
    \centering
    \begin{subfigure}[t]{0.98\linewidth}
        \centering
        \includegraphics[width=\linewidth]{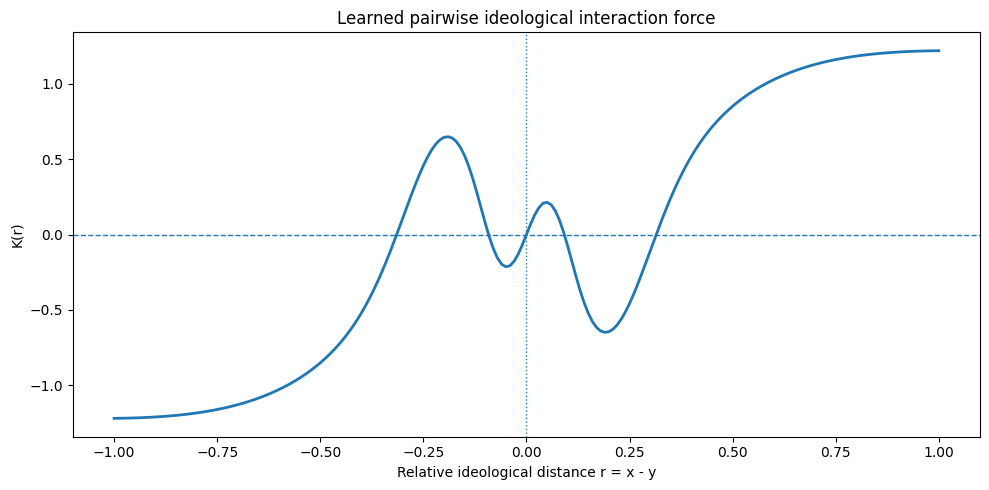}
        \caption{Learned interaction kernel $K(r)$. For $r>0$, negative
        values are attraction-like and positive values are repulsion-like.
        The fitted kernel is attraction-like at moderate separations and
        repulsion-like at larger separations, so the interaction mechanism
        is not uniformly polarizing.}
        \label{fig:voteview_inverse_kernel}
    \end{subfigure}
    \par\medskip
    \begin{subfigure}[t]{0.98\linewidth}
        \centering
        \includegraphics[width=\linewidth]{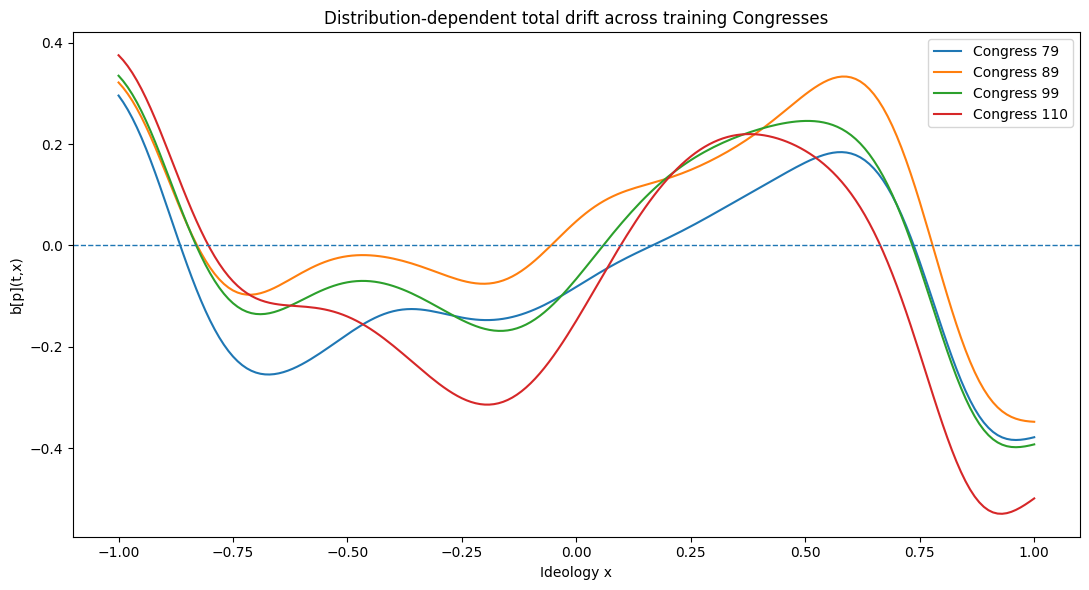}
        \caption{Distribution-dependent total drift $b[p](t,x)$ at
        selected Congresses. Positive values move mass toward higher
        scores and negative values toward lower scores. Relative to zero,
        $\operatorname{sign}(x)b[p](t,x)>0$ is locally outward and
        polarization-enhancing, while a negative value is inward. The
        fitted curves show outward transport over much of the interior
        wings but inward transport near the two extreme boundaries.}
        \label{fig:voteview_inverse_drift}
    \end{subfigure}
    \caption{Estimated nonlinear dynamics for the Voteview sample. Panel
    (a) shows that the fitted pairwise interaction changes from
    convergence-like to separation-like behavior as ideological distance
    changes. Panel (b) shows the aggregate consequence after the kernel is
    integrated against each Congress's density: the same fixed interaction
    law produces Congress-specific drift fields, with a mixture of locally
    polarizing and depolarizing transport rather than a uniformly outward
    force.}
    \label{fig:voteview_inverse_dynamics}
\end{figure}
}
The interpretation in Figure~\ref{fig:voteview_inverse_dynamics} is at the
population-density level. The inferred kernel is an effective interaction
term in the fitted model, not a causal estimate of interpersonal influence
between legislators. Changes in the empirical density can reflect
membership turnover as well as changes in the ideological positions of
continuing members.

\subsection{Shor--McCarty}
\label{sec:results_inverse_shor}

We next apply the same nonlinear modeling framework to the Shor--McCarty
state-legislator data. In the current experiment, legislators from the
balanced set of state lower chambers are pooled by calendar year to
construct an annual national density. The model is fitted to the
1998--2015 densities, while 2016--2020 are held out for forward
evaluation. Each forward path begins from the observed 2015 density, and
the simulated state is not updated using later observed densities. Table~\ref{tab:shor_inverse_results} summarizes the reconstruction errors.

\begin{table}[H]
\centering
\caption{Held-out density reconstruction errors  on the Shor--McCarty sample.}
\label{tab:shor_inverse_results}
\begin{tabular}{ccc}
\toprule
Year & MSE & IAE \\
\midrule
2016 & 0.000073 & 0.044368 \\
2017 & 0.000192 & 0.067182 \\
2018 & 0.000262 & 0.077403 \\
2019 & 0.000628 & 0.132118 \\
2020 & 0.000687 & 0.138008 \\
\midrule
Mean & 0.000368 & 0.091816 \\
\bottomrule
\end{tabular}
\end{table}

As shown in Table~\ref{tab:shor_inverse_results}, the nonlinear model has
a mean held-out density MSE of approximately $3.68\times10^{-4}$ and a
mean IAE of $0.0918$. In this experiment, the reconstruction errors rise
fairly consistently across the evaluation window: MSE increases from
$0.000073$ in 2016 to $0.000687$ in 2020, while IAE increases from
$0.044368$ to $0.138008$. The later held-out years are therefore more
difficult for the fitted dynamics to reproduce than the first two years
after the initial condition.

Figure~\ref{fig:shor_inverse_dynamics} gives the corresponding interaction
and drift diagnostics. In panel (a), the fitted Shor--McCarty kernel is
strongly negative immediately to the right of $r=0$, indicating a
short-range attraction-like contribution. At somewhat larger separation,
the kernel becomes positive before decaying back toward zero. The fitted
interaction is therefore distance-dependent: nearby ideological mass is
modeled as locally aggregating, while an intermediate separation can
produce a weaker repulsion-like contribution. As in the Voteview case,
this is not a uniformly polarizing interaction law. Panel (b) of Figure~\ref{fig:shor_inverse_dynamics} shows the total drift
for selected fitting years. The curves have multiple sign changes, so the
field contains both directions of transport across the ideological domain.
The four yearly curves are also relatively close to one another over much
of the high-density region. In this pooled-state specification, the
nonlinear dependence on the density is therefore visible but produces
more modest year-to-year changes in the aggregate drift than in the
Voteview plot. The result is better described as a mixture of local
aggregation and separation at different ideological locations than as a
single outward polarization force.

\IfFileExists{figures/shor_nonlinear_kernel.png}{
\begin{figure}[]
    \centering
    \begin{subfigure}[t]{0.98\linewidth}
        \centering
        \includegraphics[width=\linewidth]{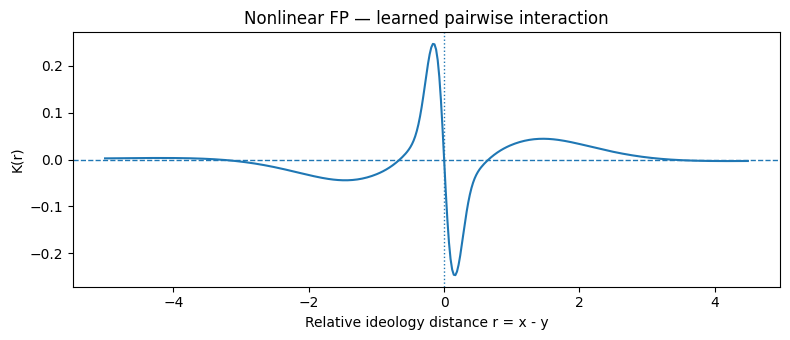}
        \caption{Learned interaction kernel $K(r)$. For $r>0$, the
        pronounced negative region close to zero is attraction-like; the
        subsequent positive region is repulsion-like. The interaction thus
        changes qualitatively with ideological distance.}
        \label{fig:shor_inverse_kernel}
    \end{subfigure}
    \par\medskip
    \begin{subfigure}[t]{0.98\linewidth}
        \centering
        \includegraphics[width=\linewidth]{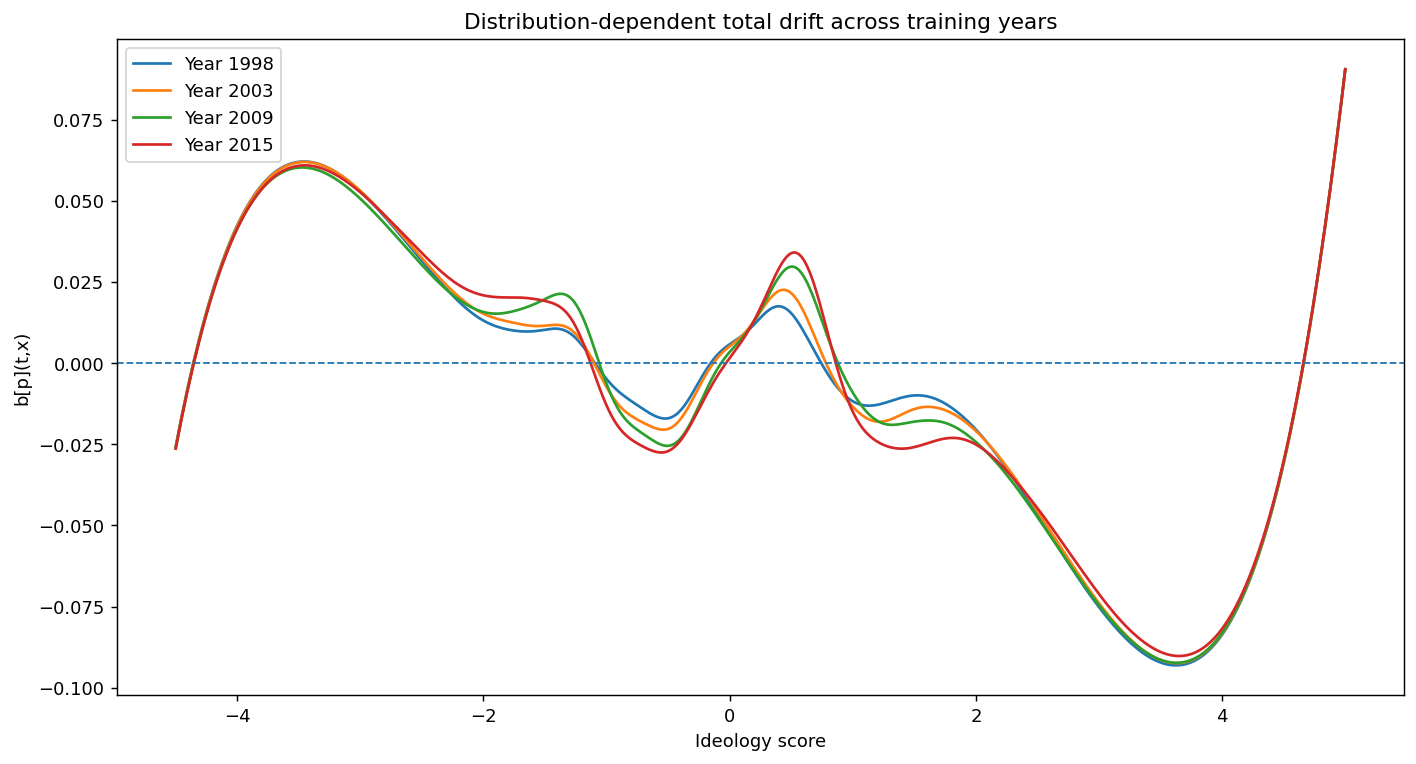}
        \caption{Distribution-dependent total drift at selected years.
        The multiple zero crossings imply a mixture of leftward and
        rightward transport across the score domain, while the close
        overlap of the yearly curves indicates comparatively modest
        time variation in the pooled-state drift field.}
        \label{fig:shor_inverse_drift}
    \end{subfigure}
    \caption{Estimated nonlinear dynamics for the Shor--McCarty sample.
    The kernel combines short-range attraction with weaker repulsion at
    larger separation, and the resulting total drift is not uniformly
    outward. The fitted mechanism therefore supports a distance-dependent
    account of clustering and separation rather than a single scalar
    pressure toward polarization.}
    \label{fig:shor_inverse_dynamics}
\end{figure}
}{}

Pooling legislators across states is useful for a first application of
the model to the Shor--McCarty data, but it does not preserve the full
state-by-chamber panel structure of the source data. The fitted interaction
term should therefore be interpreted as an effective relationship in the
pooled population rather than as a literal interaction among legislators
from different state institutions.

\subsubsection{Results across the two empirical settings}
\label{sec:results_inverse_cross_dataset}

The Voteview and Shor--McCarty applications test the same nonlinear
Fokker--Planck construction in substantially different empirical settings.
Voteview follows a single federal legislative chamber over a longer
sequence of Congresses, while the current Shor--McCarty experiment uses
annual densities pooled across state lower chambers. In both cases, the
model estimates a fixed interaction law and lets the resulting total drift
vary endogenously with the ideological distribution.

The magnitudes of MSE should not be compared directly across the two
datasets. The experiments use different ideology scales, spatial domains,
grid resolutions, and observation frequencies, and density MSE depends on
these choices. Tables~\ref{tab:voteview_inverse_results}
and~\ref{tab:shor_inverse_results} should therefore be read as
within-dataset reconstruction results rather than as a ranking of which
dataset is easier to forecast.

The interaction figures lead to a common qualitative result. In neither
dataset does the fitted kernel reduce to a uniformly repulsive mechanism.
Figure~\ref{fig:voteview_inverse_dynamics} combines attraction-like effects
at some separations with strong repulsion-like effects at larger Voteview
separations, while Figure~\ref{fig:shor_inverse_dynamics} combines a
short-range attraction-like component with weaker repulsion at
intermediate separation. The corresponding total-drift panels also contain
both outward and inward regions. The nonlinear model therefore represents
polarization as a state- and distance-dependent redistribution process,
rather than assuming that all ideological mass is continuously pushed
away from the center.

Both exercises should be interpreted as retrospective evaluations
conditional on the supplied ideology-score panels. The Voteview experiment
uses precomputed scores whose historical data vintages were not
reconstructed, and the Shor--McCarty preprocessing choices were constructed
from the available panel before the dynamics fit. The results establish
neither causal interaction between legislators nor a direct observation of
individual ideological trajectories.

The inverse-problem analysis provides two complementary results. First, Tables~\ref{tab:voteview_inverse_results} and \ref{tab:shor_inverse_results} show that the fitted nonlinear equations can be propagated beyond their estimation periods and compared with held-out density profiles in both datasets. Second, Figures \ref{fig:voteview_inverse_dynamics} and \ref{fig:shor_inverse_dynamics} show what the nonlinear specification adds to a fixed-drift model: the direction of ideological transport is generated jointly by ideological position and the current population distribution. The estimated interactions are not uniformly polarizing. Instead, their signs change with ideological distance, and the resulting total drift contains both outward and inward regions. This suggests that, within the model, changes in polarization are better represented as the aggregate outcome of competing attraction- and repulsion-like effects than as a single constant force toward ideological extremes.

\section{Conclusion}
\label{sec:results_inverse_summary}

We developed a physics-informed inverse framework for modeling legislative ideology as an evolving probability distribution, using a nonlinear and nonlocal Fokker--Planck equation to jointly infer a position-dependent background drift and a distribution-dependent interaction kernel from empirical ideological densities. The learned dynamics were then held fixed and propagated forward to evaluate their ability to reconstruct held-out density profiles in both the Voteview and Shor--McCarty datasets.

Several limitations qualify this interpretation. First, concerning the data used, movement is restricted by construction. DW-NOMINATE permits a legislator to move only along a linear trajectory over her career, prohibiting ideological reversals; Shor--McCarty assigns a 
single fixed position, revised only on party switch. Second, DW-NOMINATE coordinates lie in $[-1,1]$, so a density evolving on this domain requires boundary conditions rather than decay at infinity. Lastly, positions are agenda-dependent. Ideal points are recovered only from the votes actually held, and \citet[ch.~6]{poole2005} shows by re-scaling experiments
that the choice of roll calls affects the resulting map.
Apparent movement may reflect a changing legislative agenda rather than changing
preferences. Concerning the model used, the inferred interaction kernel should be interpreted as an effective population-level relationship rather than a causal measure of interpersonal influence. 

Future work could incorporate uncertainty in ideological scores, preserve state- and chamber-level population structure, and relax assumptions such as fixed diffusion and the low-dimensional parameterization of the drift and interaction kernel.

\newpage
\bibliographystyle{plainnat}
\bibliography{references} 

\clearpage
\appendix
\section{Estimation detail for the scaling procedures}
\label{app:scaling}
 
\subsection{DW-NOMINATE}
\label{app:dwnominate}
 
DW-NOMINATE is a random utility model. Legislator $i$'s utility for the Yea
outcome on roll call $j$ is $U_{ijy} = u_{ijy} + \varepsilon_{ijy}$, and the
legislator votes Yea when $U_{ijy} > U_{ijn}$. The deterministic part is Gaussian
in distance,
\begin{equation}
u_{ijy} \;=\; \beta \exp\!\left( -\tfrac{1}{2} \sum_{k=1}^{s} w_k\, d_{ijky}^{2} \right),
\qquad d_{ijky}^{2} = (X_{ik} - O_{jky})^{2},
\label{eq:normutility}
\end{equation}
where the $w_k > 0$ are salience weights permitting elliptical indifference
curves and $\beta$ is an overall noise parameter proportional to the error
variance \citep[eq.~4.2]{poole2005}. The Gaussian form, rather than the
quadratic, models alienation and indifference: a legislator distant from both
alternatives is nearly indifferent between them. Errors are independent normal
draws, so $\varepsilon_{ijn} - \varepsilon_{ijy} \sim N(0,1)$ and
\begin{equation}
P_{ijy} \;=\; \Phi\!\left[ \beta \left(
\exp\!\Big( -\tfrac{1}{2} \textstyle\sum_{k} w_k d_{ijky}^{2} \Big)
- \exp\!\Big( -\tfrac{1}{2} \textstyle\sum_{k} w_k d_{ijkn}^{2} \Big)
\right) \right]
\label{eq:probyea}
\end{equation}
\citep[eqs.~4.8, 4.11]{poole2005}. Positions vary over sessions as a polynomial
in Legendre basis functions,
\begin{equation}
X_{ikt} \;=\; \chi_{ik0} + \chi_{ik1} L_1(t) + \cdots + \chi_{ikv} L_v(t).
\label{eq:trajectory}
\end{equation}
 
\paragraph{Objective.} Roll calls are parameterized by the midpoint of their two
outcomes, $Z_{jkt}$, and the half-distance between them, $\delta_{jkt}$.
Collecting
$\Theta = \{ \{\chi_{ikv}\}, \{Z_{jkt}\}, \{\delta_{jkt}\}, \beta, \{w_k\} \}$
and writing $C_{ijt\tau} = 1$ when legislator $i$ casts choice $\tau$ on roll call
$j$ in session $t$, the estimator maximizes
\begin{equation}
\mathcal{L}(\Theta) \;=\; \sum_{t=1}^{T} \sum_{i=1}^{p_t} \sum_{j=1}^{q_t} \sum_{\tau}
C_{ijt\tau} \ln P_{ijt\tau},
\label{eq:loglik}
\end{equation}
subject to the unit hypersphere constraint on $\chi_{i\cdot 0}$ and $Z_{jkt}$
\citep[eqs.~4.15--4.16]{poole2005}. Abstentions are treated as missing and drop
from the sums.
 
\paragraph{Estimation.} Equation~\eqref{eq:loglik} is separable across roll calls
once legislator and utility parameters are fixed, and across legislators once
roll call and utility parameters are fixed. This block structure makes a problem
with hundreds of thousands of parameters tractable by coordinate ascent. Starting
values come from the agreement-score matrix, converted to squared distances,
double-centred and eigendecomposed, with roll call starting values from the
cutting plane procedure. The procedure then cycles over the utility parameters,
the roll call parameters (updated by BHHH), and the legislator trajectory
coefficients. Against the block structure, the objective is not globally concave
under Gaussian utility, so the solution depends in principle on starting values.
 
\paragraph{Hyperparameters.} Voteview uses $s = 2$ dimensions and the linear trajectory
$v = 1$, which \citet{poolerosenthal1997} find the best trade-off between
explanatory power and parameter count. \citet{poole2005} reports $\beta$ near
$5.0$ for recent scalings, with the salience weights found via grid search over the
unit square.

Near-unanimous roll calls, conventionally those with a minority side below about
$2.5\%$, are dropped, as are legislators casting very few votes.
A further known issue is that the parameter count grows with both legislators and
roll calls, placing the model outside standard consistency results and making
analytic standard errors difficult; \citet{poole2005} recommends bootstrap
alternatives.
 
\subsection{Shor--McCarty}
\label{app:shormccarty}
 
\paragraph{Data.} State roll calls are assembled from legislative journals for
all fifty states, generally from the mid-1990s onward, digitised by OCR scanning at
roughly $98\%$ recognition and covering more than 18,000 legislators. The
National Political Awareness Test, administered by Project Vote Smart, supplies
the bridging instrument. NPAT items are posed in yes/no form, the majority are
identical across states, and many are shared with the congressional survey. Over
1996--2009 \citet{shor2011} use 5,747 unique questions covering 563 members
of Congress and 5,638 state legislators, at an overall response rate near one
third.
 
\paragraph{Within-state estimation.} Each chamber is scaled separately by
Bayesian item response theory \citep{clinton2004,jackman2000}, implemented in
\texttt{pscl}. The IRT formulation assumes the same spatial model as NOMINATE but uses
quadratic rather than normal utility, reducing the choice probability to a probit link in the
legislator's position and the item's discrimination and difficulty parameters;
priors are placed on all parameters and the posterior sampled by MCMC.
The one-dimensional model classifies from $78\%$ of choices in Nebraska to $94\%$
in California, with APRE from $22\%$ to $79\%$. A second dimension raises average
classification by $1.4\%$.
 
\paragraph{Bridging.} Survey respondents from all states and Congress are scaled
jointly to define the common space. For each state $j$ and dimension, the
respondent's common space score $n_i$ is regressed on her roll call score $x_i$,
\begin{equation}
n_i \;=\; \alpha_j + \beta_j x_i + \theta_j R_i + \xi_i,
\label{eq:bridge}
\end{equation}
with $R_i$ indicating Republican membership. The $\theta_j$ term addresses the
concern of \citet{ansolabehere2001} that partisan pressure makes roll call records
more polarised than underlying preferences, which would bias $\alpha_j$ and
$\beta_j$ if omitted. The estimated $\theta_j$ cluster near zero, and
\citet{shor2011} release the party-free specification as primary. Fitted
values impute common space scores for non-respondents and bridge legislators serving
in both chambers or across sessions link those scales.
 
\paragraph{Validation and known issues.} Respondent means differ significantly
from the full legislature in ten states, and distributions differ in
twenty-nine; \citet{shor2008} argue by simulation that bridge actors
need not be representative for the projection to be consistent, as ordinary least
squares does not require representative regressors. Survey-based and roll
call--based positions correlate highly within states on the first dimension.
Because each legislator receives one fixed position, the dataset admits no
within-career drift---a stronger restriction than DW-NOMINATE's linear trajectory.


\end{document}

%% file: related_work_Brianonly.tex
%
%

\label{sec:related}

The spatial model of roll-call voting provides the ideal-point estimates this
paper takes as input, and its properties are well documented
\citep{poolerosenthal1997,poole2005,carroll2009,clinton2009}. Work in
this tradition has largely characterised polarization through individual
positions or scalar summaries such as party medians, with attention to whether
estimates remain comparable across eras and changing agendas
\citep{caughey2016} and to whether distributional change reflects member
replacement or within-member adaptation \citep{bonica2014}. A smaller body of
work treats the ideological distribution itself as the object of study.
\citet{lanzetti2022} model political opinion as a measure evolving by
Wasserstein gradient flow and calibrate against congressional party
distributions, and \citet{xu2024} fit a nonlinear drift--diffusion model to
congressional ideological distributions. Both prescribe the dynamics and fit
their parameters; we instead infer the interaction law itself from the observed
density sequence.


Kinetic models derive population-level equations for opinion from rules of
pairwise exchange, yielding Fokker--Planck limits in which compromise, noise and
clustering appear as drift and diffusion \citep{toscani2006,during2009}. Later
work extends the framework to leadership, segregation and network structure
\citep{during2015,albi2023}. These models supply the language in which our
Equation~\eqref{eq:nl-evolution} is written and justify its form as a continuum limit of individual
interaction rather than an arbitrary choice of operator. Their interaction
mechanisms, however, are specified in advance; for legislative data the
effective forces are unknown and are what we wish to estimate.

Equation~\eqref{eq:nl-evolution} belongs to the class of nonlocal aggregation-diffusion equations,
in which transport by a convolution $K * p$ is balanced against linear
diffusion; \citet{carrillo2019} survey their dynamics and asymptotics. The
regime relevant here is that of kernels combining attraction at some
separations with repulsion at others, which has been studied for its
equilibrium structure: such kernels can produce concentration into a single
cluster, separation into several, or bounded swarm-like states depending on the
relative strength and range of the two effects
\citep{fetecau2011,fetecau2013}. The kernels we recover in both empirical
settings have this mixed character, so this literature supplies the vocabulary
for describing them and a basis for asking what configurations the fitted law
implies.


Recovering an unknown interaction kernel from data is an established inverse
problem. \citet{lu2019kernels} and \citet{bongini2017} estimate pairwise
interaction laws nonparametrically by expanding the kernel in a basis and
fitting its coefficients against observed particle trajectories, the strategy
our Equation~\eqref{eq:nl-kernel} follows. Because we observe population densities rather than
individual paths, the closer setting is that of \citet{lang2022}, who learn
interaction kernels directly from the mean-field equation; related approaches
combine trajectory and density information \citep{mavridis2020} or additionally
recover the diffusion term, which we hold fixed \citep{albi2026}. Our
formulation also sits within physics-informed approaches to forward and inverse
PDE problems \citep{raissi2019}, which have been applied to Fokker--Planck
inference from particle observations \citep{chen2021} and to coefficient
discovery in empirical settings \citep{camporeale2022}, and within a broader
literature on inferring stochastic dynamics from aggregate or cross-sectional
observations \citep{ma2021,maddu2024}. A known difficulty in this setting is
identifiability: distinct drift and diffusion pairs can generate nearly
identical observed marginals, so conclusions depend on temporal resolution and
on the structural restrictions imposed \citep{guan2024}. Our low-dimensional
bases, fixed diffusion constant and no-flux conditions are such restrictions,
and we interpret the recovered law accordingly.



%% file: data_sources.tex
\label{sec:data}
We use two datasets of estimated ideological positions. The first is
DW-NOMINATE scores for members of the United States Congress, distributed by the
Voteview project \citep{voteview} and estimated by the procedure of
\citet{mccarty1997}, described in full by \citet{poole2005}. The second is
common-space estimates for members of all fifty state legislatures, constructed
by \citet{shor2011} and distributed as the Individual State Legislator
Shor--McCarty Ideology Data \citep{shor2023}.
 
Construction of both datasets relies on the same spatial model of legislative choice. A legislator is a
point $x_i$ in a low-dimensional policy space; each roll call offers two
alternatives located in that space; the legislator votes for whichever yields
higher utility. Positions are never observed. They are recovered by inverting
this model against the matrix of binary votes, which makes the resulting
coordinates latent quantities whose substantive reading---conventionally, a
first dimension running from liberal to conservative---is assigned after
estimation rather than imposed before it \citep[ch.~3]{poole2005}. A
one-dimensional model classifies roughly $90\%$ of congressional votes
correctly, which is what justifies treating legislative ideology as a scalar.
Appendix~\ref{app:scaling} gives the utility specification, the objective
function, and the estimation procedure for each dataset.
 
\subsubsection{How the two scales are made comparable}
\label{subsec:comparability}
 
The property that matters for our purposes is not accuracy but
comparability. A spatial model's coordinates are identified only up to an
affine transformation of the space, so two legislatures scaled separately yield
two sets of numbers whose properties cannot be reasonably compared. Any claim that a
distribution of positions has spread over time, or that two bodies differ in
their spread, presupposes a shared scale. The two datasets construct that
scale by different means.
 
DW-NOMINATE estimates all Congresses jointly under one metric. Each legislator's
position is constrained to a low-degree polynomial trajectory in time, so a
member serving across many Congresses contributes one trajectory rather than a
sequence of unrelated estimates, and thereby ties successive Congresses together.
Coordinates are confined to a unit hypersphere, placing each dimension on
$[-1,1]$.
 
For Shor and McCarty, legislators in different states never
vote on the same bills, and too few move to Congress to serve as bridges. They
use instead the National Political Awareness Test (NPAT), a candidate survey whose items
are largely identical across states and shared with Congress. Scaling all survey
respondents jointly defines a common space. Then, each state chamber is scaled
separately from its own roll calls and projected onto that common space by
regression, with positions imputed for the roughly two-thirds of NPAT non-respondents. As a result, the published scores are rescaled roll call ideal
points for respondents and non-respondents alike.
 
Table~\ref{tab:comparison} summarises the two procedures. Because the underlying
spatial model is common to both, and because NOMINATE and item-response estimates
are known to agree closely in data-rich settings
\citep{carroll2009,clinton2009}, we treat the datasets as measuring the
same latent construct on separately constructed but internally consistent scales.
 
\begin{table}[htbp]
\centering
\caption{The two ideological scaling procedures.}
\label{tab:comparison}
\small
\begin{tabularx}{\textwidth}{@{}l >{\raggedright\arraybackslash}X >{\raggedright\arraybackslash}X@{}}
\toprule
 & \textbf{DW-NOMINATE (Voteview)} & \textbf{Shor--McCarty common space} \\
\midrule
Population & U.S. House and Senate & 50 state legislatures; chambers plus Congress \\
\addlinespace
Input & Congressional roll calls & State legislative roll calls; NPAT survey \\
\addlinespace
Utility / link & Gaussian & Quadratic (probit) \\
\addlinespace
Estimation & Maximum likelihood, block coordinate ascent & Bayesian item response theory, MCMC \\
\addlinespace
Bridging & Members serving across Congresses; joint estimation under one metric & Common survey items across states and Congress \\
\addlinespace
Time variation & Linear trajectory per legislator & None; one fixed point per legislator \\
\addlinespace
Support of dim.~1 & $[-1,1]$ & Set by the survey scaling \\
\bottomrule
\end{tabularx}
\end{table}

%% file: Brian.tex
\label{sec:nl-method}

Let $p(t,x)$ be the density of ideology scores at time $t$ over the
interval $I=[x_L,x_R]$, normalized so that $\int_I p(t,x)\,dx=1$. We
build the observed densities from legislator scores using kernel
density estimation (KDE) and model their evolution with a
Fokker--Planck equation,
\begin{equation}
    \partial_t p+\partial_x(bp)-D\partial_{xx}p=0,
    \label{eq:nl-fp-start}
\end{equation}
in which the drift $b$ captures systematic movement and the constant
$D>0$ captures diffusion. If the drift depended only on position, a
legislator at $x$ would feel the same push no matter how everyone else
was distributed. That seems too restrictive for ideology, where
one stands is plausibly shaped by where others stand. We therefore let
part of the drift depend on the current distribution itself, so that
the same position can experience different forces in different years.

We split the drift into a background component $b_{\mathrm{ext}}(x)$,
which depends only on position, and an interaction component. The
interaction is described by a kernel $K(r)$, which gives the effect
that mass at $y$ exerts on mass at $x$ as a function of their
separation $r=x-y$. Because $p(t,y)\,dy$ is the share of the population
near $y$, adding up these effects across the interval gives
\begin{equation}
    b[p](t,x)=b_{\mathrm{ext}}(x)
        +\int_I K(x-y)p(t,y)\,dy.
    \label{eq:nl-drift}
\end{equation}
The sign of $K$ has a direct reading: for $r>0$, a positive value
pushes mass at $x$ away from $y$ (repulsion), and a negative value
pulls it toward $y$ (attraction). The background term is fixed, but the
interaction term shifts as the population redistributes. What we learn,
then, is not a separate drift curve for each year but a single rule
that turns any density into a drift field.

Substituting \eqref{eq:nl-drift} into \eqref{eq:nl-fp-start} gives
\begin{equation}
    \partial_t p+
    \partial_x\!\left[
        p(t,x)\left(b_{\mathrm{ext}}(x)
        +\int_I K(x-y)p(t,y)\,dy\right)
    \right]
    -D\partial_{xx}p=0.
    \label{eq:nl-evolution}
\end{equation}
The equation is nonlinear, since $p$ both determines the drift and is
carried by it, and nonlocal, since the drift at $x$ depends on the
density everywhere in $I$. At the endpoints we require that no mass
enters or leaves:
\begin{equation}
    J[p]=b[p]p-D\partial_xp,
    \qquad J[p](t,x_L)=J[p](t,x_R)=0.
    \label{eq:nl-boundary}
\end{equation}
Once estimated, $b_{\mathrm{ext}}$ and $K$ do not change over time;
any time variation in the total drift comes entirely through $p$.

To keep the model small and the learned functions smooth, we expand
both in low-dimensional bases. Writing
$\widetilde x=2(x-x_L)/(x_R-x_L)-1$ for the rescaled position, we set
\begin{align}\label{eq:nl-kernel}
   \begin{split} b_{\mathrm{ext}}(x)
      &=B_{\max}\tanh\!\left(\sum_{k=0}^{5}c_kP_k(\widetilde x)\right),\\
    K(r)
      &=K_{\max}\tanh\!\left(\sum_{m=1}^{5}a_m\psi_m(r)\right),
    \qquad\psi_m(r)=\frac{r}{\ell_m}
                  \exp\!\left(-\frac{r^2}{2\ell_m^2}\right),\end{split}
\end{align}
where $P_k$ are Legendre polynomials. The interaction scales $\ell_m$
are 0.15, 0.30, 0.60, 1.20, and 2.40 in the original Shor--McCarty
score units, so the kernel can represent both short- and long-range
effects. We fix $B_{\max}=K_{\max}=0.5$, which caps the size of either
force, and learn only eleven numbers: the six coefficients $c_k$ and
the five coefficients $a_m$. Because every basis function $\psi_m$ is
odd, the kernel automatically satisfies $K(-r)=-K(r)$ and $K(0)=0$, so
a legislator exerts no force on itself and pairwise effects are
symmetric.

Let $p_{\mathrm{obs}}$ be the empirical KDE panel and $\widetilde p$ a
smoothed version of it. We hold $\widetilde p$ fixed and estimate its
time and space derivatives by finite differences. For a coefficient
vector $\theta=(c_0,\ldots,c_5,a_1,\ldots,a_5)$, the amount by which
the smoothed data fail to satisfy \eqref{eq:nl-evolution} is measured
by the residual
\begin{equation}
    R_\theta=
    \partial_t\widetilde p+
    \partial_x\!\left(b_\theta[\widetilde p]\widetilde p\right)
    -D\partial_{xx}\widetilde p,
    \label{eq:nl-residual}
\end{equation}
with the interaction integral approximated on the grid by
$\Delta x\sum_j K_\theta(x_i-x_j)\widetilde p(t,x_j)$. We choose
$\theta$ by minimizing, with Adam,
\begin{equation}
    \mathcal L(\theta)=
    \langle R_\theta^2\rangle_{\mathrm{int}}
    +5\mathcal L_{\mathrm{BC}}
    +2\times10^{-4}\mathcal L_{\mathrm{coef}}
    +5\times10^{-4}\langle b_\theta[\widetilde p]^2\rangle.
    \label{eq:nl-loss}
\end{equation}
Angle brackets denote averages over grid points, and the subscript
$\mathrm{int}$ indicates that the first and last fitting times are left
out, since time derivatives are least reliable there. The first term
asks the model to reproduce the observed dynamics; $\mathcal L_{\mathrm{BC}}$ is the sum of the mean squared fluxes at the
two endpoints and enforces the no-flux condition; the third,
$\mathcal L_{\mathrm{coef}}=\frac16\sum_{k=0}^{5}c_k^2+
\frac15\sum_{m=1}^{5}a_m^2$, keeps the coefficients modest; and the
last discourages unnecessarily large drifts. Note that the density
enters this step only through the smoothed data $\widetilde p$; unlike
some physics-informed approaches, we do not train a separate network
to represent it.

To check that the learned law actually reproduces the observed
trajectory, we freeze the coefficients, start from the observed
density $p(t_0,x)=p_{\mathrm{obs}}(t_0,x)$, and solve
\eqref{eq:nl-evolution} forward with a finite-volume scheme. The drift
$b[p]$ is recomputed from the evolving density at every stage, so the
law stays the same while the forces it produces respond to the
changing distribution. The solver uses upwind differencing for
transport, centered differences for diffusion, and a two-stage
explicit time step; it enforces zero flux at the endpoints and, after
each step, clips negative values and renormalizes.

The two outputs answer different questions. The kernel $K(r)$ shows the
fitted pairwise interaction, that is, how mass at one position acts on
mass at another at a given distance, while snapshots of $b[p](t,x)$ at
several times show what those interactions add up to for the
population as a whole. Since the sample pools state legislators
nationally, these interactions should be read as descriptive,
population-level patterns rather than identified causal effects
between individual legislators.